\documentclass[11pt,a4paper]{article}

\usepackage[utf8]{inputenc}
\usepackage[T1]{fontenc}
\usepackage{amsmath,amssymb,amsthm}
\usepackage{booktabs}
\usepackage{hyperref}
\usepackage{geometry}
\usepackage{cite}
\usepackage{array}
\usepackage{xcolor}
\usepackage{enumitem}
\usepackage{algorithm}
\usepackage{algpseudocode}
\usepackage{float}
\usepackage{longtable}
\usepackage[font=small,labelfont=bf,skip=4pt]{caption}
\newtheorem{theorem}{Theorem}
\newtheorem{proposition}[theorem]{Proposition}
\newtheorem{lemma}[theorem]{Lemma}

\newcommand{\NOT}{\mathrm{NOT}}
\newcommand{\CNOT}{\mathrm{CNOT}}
\newcommand{\QC}{\mathrm{QC}}
\newcommand{\id}{\mathrm{id}}

\newcommand{\imp}[1]{\textbf{#1}}

\let\oldthebibliography\thebibliography
\renewcommand{\thebibliography}[1]{\oldthebibliography{#1}\setlength{\itemsep}{0.5pt}\setlength{\parskip}{0pt}}

\title{\vspace{-1.2cm}Provably Optimal Synthesis of 4-Bit Reversible Circuits\\ under Quantum NCT Gate Costs}

\author{Kamil Szczepanik \qquad Krzysztof Podlaski\\[0.6ex]
{\normalsize Faculty of Physics and Applied Informatics, University of Lodz, Lodz, Poland}}

\date{}

\begin{document}

\maketitle

\begin{abstract}
We present a method that, for any 4-bit reversible function, finds an NCT circuit of minimum quantum cost and proves
that it is optimal.
The method is an exhaustive search guided by precomputed tables of exact costs and of lower bounds.
Every entry of these tables is verified.
We apply the method to the 38 benchmark functions for which we could verify a published NCT circuit; to our
knowledge, none of these circuits had been proved optimal.
For 22 functions the published circuit turns out to be optimal.
For the other 16 our circuit is cheaper: by 1 to 4 where the published circuit had been optimized for the quantum
cost (twelve functions), and by 3 to 38 where it had not (four functions).
Each optimum is found and proved in less than 20 seconds.
\end{abstract}

\section{Introduction}
\label{sec:intro}

Reversible circuits are compared by several measures, such as the gate count, the quantum cost, the circuit depth and
the number of additional lines~\cite{saeedi2013survey}.
We consider the quantum cost, which is the number of elementary one- and two-qubit gates into which the gates of the
circuit decompose~\cite{barenco1995,saeedi2013survey}.
In the NCT library, which consists of NOT, CNOT and Toffoli gates, a Toffoli gate costs more than a NOT or a
CNOT gate (Section~\ref{sec:costmodel}).
A circuit with the fewest gates is therefore not, in general, a circuit of the lowest quantum cost.

For the 4-bit benchmark functions, many circuits have been published, but, to our knowledge, none of them has been
proved to have the minimum quantum cost in the NCT library. A cheaper circuit may therefore exist.
This paper presents a method that finds an NCT circuit of minimum quantum cost for any given 4-bit reversible
function and proves that it is optimal, and applies it to the 38 benchmark functions that have a published NCT circuit which we could verify.

\paragraph{Related work.}
A circuit with the minimum number of gates can be computed for every 4-bit reversible
function~\cite{golubitsky2011dac,golubitsky2010}; no function needs more than 15 gates.
In terms of elementary quantum gates, exact results exist for small functions only~\cite{hung2006optimal}.
Other exact methods use a SAT or SMT solver to decide whether a circuit within a given budget
exists~\cite{grosse2009exact,lin2026sat,guo2026smt}.
In~\cite{lin2026sat,guo2026smt} they are applied to S-boxes, and the budget is the number of NCT gates, the number of
Toffoli gates, the circuit depth or the number of lines.
Lin et~al.~\cite{lin2026sat} also minimize the quantum cost: for seven 4-bit S-boxes, all even permutations, they
report optimal circuits of NOT, CNOT and two-control Toffoli gates, where the output bits may appear on any lines.
For circuits decomposed further into Clifford and $T$ gates, constructions with minimal $T$-depth or minimal width
are given in~\cite{huang2025eurocrypt}.
The synthesis methods in general use, transformation-based~\cite{miller2003dac},
cycle-based~\cite{saeedi2010cycle}, BDD-based~\cite{wille2010bdd}, template matching~\cite{maslov2005templates},
search-based~\cite{kerntopf2004}, spectral~\cite{podlaski2021walsh} and evolutionary~\cite{wang2015vlea}
(see the survey~\cite{saeedi2013survey}), are heuristic: they scale to many lines and carry no proof of optimality.

For the quantum cost of the benchmark functions over NCT, only the costs of specific circuits have been published.
Szyprowski and Kerntopf~\cite{szyprowski2011qc} enumerated all circuits of a function with the minimal gate count
and with up to three gates more and selected the cheapest. As the authors note, this does not guarantee a minimal
quantum cost, because the gate count of a cost-minimal circuit is not known.
Wang et~al.~\cite{wang2015vlea} minimize the quantum cost of NCT circuits with an evolutionary algorithm.
For the NCT library itself, to our knowledge, no proof of quantum-cost optimality has been published for the
standard 4-bit benchmarks.

\paragraph{Contributions.}
The contributions of this paper are the following.
\begin{itemize}[nosep]
  \item A general method for the exact quantum cost of a 4-bit reversible function. The
        input is any of the $16! \approx 2.1\cdot 10^{13}$ functions, and the tables are built
        once and serve all of them. Its parts are a search in layers of equal path weight, expanded in parallel
        with complete duplicate detection in memory or on disk (Section~\ref{sec:search}), a perimeter around the
        identity with the exact cost of up to $1.6\cdot 10^{9}$ classes of functions
        (Section~\ref{sec:perimeter}), and lower bounds that follow the non-uniform gate costs
        (Section~\ref{sec:heuristics}).
  \item Certificates of the tables on which the proofs rest: every one of the $1.6\cdot 10^{9}$ entries of the
        perimeter is checked to hold the exact cost, and every entry of the pattern databases to be a lower
        bound, so that the proofs do not depend on the programs that built the tables (Section~\ref{sec:validation}).
  \item The minimum quantum cost in the NCT library of each of the 38 functions, with an optimal circuit, and the
        resulting assessment of the published NCT circuits (Section~\ref{sec:results}).
\end{itemize}

\paragraph{Organization.}
Section~\ref{sec:costmodel} fixes the notation, the gate library, its costs and the shortest-path formulation.
Section~\ref{sec:search} presents the search and its correctness, Section~\ref{sec:heuristics} the perimeter
and the lower bounds, Section~\ref{sec:validation} the verification and Section~\ref{sec:results} the results.
The appendices contain the proofs of admissibility, the truth tables and an optimal circuit of every function.

\section{Preliminaries}
\label{sec:costmodel}

\subsection{Gates and Costs}

A circuit acts on four lines that carry the bits $x_1,\ldots,x_4$.
The NCT library, denoted by $\mathcal{L}$, consists of the NOT gate, the CNOT gate and the Toffoli gates with two and with three
controls~\cite{toffoli1980}, which we write $\NOT(t)$, $\CNOT(a;t)$, $T_3(a,b;t)$ and $T_4(a,b,c;t)$.
Each of them inverts the bit of its target line $t$ when all of its control lines carry~1, and NOT inverts it
always.
Placing the gates on the four lines in all possible ways gives $4 + 12 + 12 + 4 = 32$ gates, each of which is its own inverse.

A circuit is a sequence of gates, applied from left to right.
It computes a reversible function, a permutation $\pi$ of the 16 values $x = 8x_1 + 4x_2 + 2x_3 + x_4$; line~1
thus holds the most significant bit.
We give a function by its truth table $[\pi(0),\ldots,\pi(15)]$ and call the 16 positions of the table its
rows.
The identity is $\id$, the permutation of a gate $g$ is $\pi_g$, and a product is read from the right, so
$\pi\rho$ applies $\rho$ first and a circuit with the gates $g_1,\ldots,g_m$ computes
$\pi_{g_m}\cdots\pi_{g_1}$.
The 32 gates generate all $16!$ functions~\cite{shende2003}.

The quantum cost of a gate is the number of one-qubit and two-qubit gates from which it is built.
Barenco et~al.~\cite{barenco1995} build $T_3$ from five two-qubit gates, which is the
minimum~\cite{yu2013toffoli}, and $T_4$ on four lines without ancilla from $2^4 - 3 = 13$
\cite[Lemma~7.1]{barenco1995}.
The quantum cost $\QC(g)$ of a gate $g$ is therefore 1 for NOT and CNOT, 5 for $T_3$ and 13 for $T_4$.
Both constructions are exact; the cheaper implementations that are correct only up to a relative
phase~\cite{barenco1995,maslov2016rtof} are not used.
Implementations that are not assembled gate by gate from these constructions, or that use ancillary qubits, are
not considered.

The cost of a circuit is the sum of the costs of its gates.
We write $\QC(\pi)$ for the smallest cost of a circuit that computes $\pi$ and call a circuit of this cost
optimal.

\paragraph{Costs of published circuits.}
The costs stated on the benchmarks page~\cite{maslovbench} and by Szyprowski and
Kerntopf~\cite{szyprowski2011qc} count a $T_3$ gate with an adjacent CNOT on its controls (a Peres
gate~\cite{peres1985} or its inverse) as 4 instead of 6~\cite{hung2004quantum,maslov2003improved}.
For the comparison in Section~\ref{sec:results} every published circuit is priced again gate by gate, which is the
measure $c$ of Wang et~al.~\cite{wang2015vlea}, so a cost given there can be higher than in its source.

\subsection{The Cayley Graph and the States}
\label{sec:graph}

The 32 gates generate the symmetric group on the 16 rows, and $\QC(\pi)$ is the length of a shortest word for
$\pi$ in these generators when every generator counts with its cost.
Let $G$ be the corresponding weighted Cayley graph: its vertices are the $16!$ functions, and for every
$g \in \mathcal{L}$ the vertices $\sigma$ and $\sigma\pi_g$ are joined by an edge of weight $\QC(g)$.
With $d$ the distance in $G$ we have $\QC(\sigma) = d(\sigma,\id)$, since the gates are involutions and the
gates along a path from $\sigma$ to $\id$, read in this order, form a circuit of $\sigma$.
The search of Section~\ref{sec:search} proceeds from the given function towards the identity, and the functions it
meets are called \emph{states}.
A lower bound $h$ on $d(\cdot,\id)$ is an \emph{admissible} heuristic~\cite{hart1968}.

A state is stored as four 16-bit words, one per output line: bit $x$ of the word of line $j$ is the bit on line
$j$ of $\sigma(x)$.
We call this word column $j$ of $\sigma$ and write $\sigma_j$ for the Boolean function it encodes; the four words
form a 64-bit key.
Since $(\sigma\pi_g)(x) = \sigma(\pi_g(x))$, a gate re-indexes the rows of all four columns in the same way, so
column $j$ of $\sigma\pi_g$ is determined by column $j$ of $\sigma$ and by $g$ and is read from a lookup table.
The column bounds of Section~\ref{sec:heuristics} rest on this
property~\cite{podlaski2021walsh}.

\subsection{Symmetries}
\label{sec:symmetry}

Following~\cite{golubitsky2010}, two symmetries preserve the quantum cost: a relabeling of the
lines, applied to inputs and outputs simultaneously (24 relabelings), and inversion, since every gate is an
involution.
They generate a group $\Gamma$ of order 48, and the images of $\sigma$ under $\Gamma$ form its symmetry class.

\subsection{Parity}
\label{sec:parity}

Permutations of the rows are even or odd~\cite{dummit2004}.
A gate exchanges the rows that differ in the target bit and have all control bits equal to 1.
On four lines a NOT gate is therefore a product of 8 disjoint transpositions, a CNOT gate of 4 and a $T_3$ gate of 2,
so all three are even, whereas $T_4$ exchanges only the two rows whose three control bits are 1 and is
a single transposition, hence odd~\cite{shende2003}.
Consequently only a $T_4$ edge changes the parity of a state, and an odd function cannot be realized without a
$T_4$ gate.

\section{The Search}
\label{sec:search}

\subsection{Algorithm and Correctness}

To prove $\QC(\pi) = U$ we must show that no circuit of $\pi$ of cost at most $U - 1$ exists.
The search uses two ingredients described in Section~\ref{sec:heuristics}: an admissible heuristic $h$, and the
perimeter, a table with the exact cost of every function of cost at most~$R$.
For a bound $B$, the search starts from $\pi$ and proceeds in layers, where layer $g$ is the set of states
first reached with the path weight $g$.
The layers are built in order of increasing $g$, as in Dijkstra's algorithm with a bucket queue for integer
weights~\cite{dijkstra1959,dial1969}, and a whole layer is expanded in one step, in parallel.
A state is expanded when its 32 children $\sigma\pi_g$ are generated and evaluated.
Duplicate detection is complete, i.e., within one bound every state is expanded at most once.
A state $\sigma$ is pruned when $g + h(\sigma) > B$.
A state reached at the layer $g$ and found in the perimeter with the distance $c$ gives a circuit of cost $g + c$.
Algorithm~\ref{alg:search} gives the search for one bound.
This is breadth-first heuristic search in the sense of Zhou and Hansen~\cite{zhou2006bfhs}, with weighted layers.

\begin{algorithm}[H]
\caption{Layered search for $\pi$ with the bound $B$, an admissible heuristic $h$, and a perimeter that stores the
exact distance $c(\sigma)$ to the identity of every state $\sigma$ in it.}
\label{alg:search}
\noindent\textbf{Require:} a reversible function $\pi$, a bound $B$\par
\noindent\textbf{Ensure:} $\QC(\pi)$ if $\QC(\pi) \le B$, otherwise \textsc{none}\par
\begin{algorithmic}[1]
\State $L_0 \gets \{\pi\}$; \ $L_g \gets \emptyset$ for $1 \le g \le B$; \ $\mathit{best} \gets \infty$
\For{$g = 0, 1, \ldots, B$}
  \State $L_g \gets L_g \setminus \bigcup_{g' < g} L_{g'}$ \Comment{complete duplicate detection}
  \ForAll{$\sigma \in L_g$ \textbf{in parallel}}
    \If{$\sigma$ is in the perimeter}
      \State $\mathit{best} \gets \min(\mathit{best},\, g + c(\sigma))$ \Comment{exact remaining distance; $\sigma$ is not expanded}
    \Else
      \ForAll{gates $\gamma$ of the library}
        \State $\sigma' \gets \sigma\pi_\gamma$; \ $g' \gets g + \QC(\gamma)$
        \If{$g' + h(\sigma') \le B$}
          \State add $\sigma'$ to $L_{g'}$
        \EndIf \Comment{otherwise $\sigma'$ is pruned}
      \EndFor
    \EndIf
  \EndFor
\EndFor
\State \Return $\mathit{best}$ if $\mathit{best} \le B$, otherwise \textsc{none}
\end{algorithmic}
\end{algorithm}

\begin{proposition}[Correctness]
\label{prop:sound}
Let the heuristic $h$ used for pruning in line~10 of Algorithm~\ref{alg:search} be admissible, i.e.,
$h(\sigma) \le d(\sigma,\id)$ for every state $\sigma$.
If a circuit of $\pi$ of cost at most $B$ exists, the algorithm with the bound
$B$ returns $\QC(\pi)$. Otherwise it returns \textup{\textsc{none}}.
\end{proposition}
\begin{proof}
Suppose that $c := \QC(\pi) \le B$, and let $\rho_0 = \pi, \rho_1, \ldots, \rho_m = \id$ be the states along
an optimal circuit of $\pi$, with $a_r := d(\pi,\rho_r)$.
The remaining part of the circuit takes $\rho_r$ to the identity, so $a_r + d(\rho_r,\id) = c$, and since $h$ is
admissible, $a_r + h(\rho_r) \le c \le B$: no state of the circuit is pruned in line~10 when it is generated with
the weight $a_r$.
Line~3 removes a state only if an earlier layer already contains it, and no state is reached with a weight
below its distance from $\pi$.
By induction on $r$, $\rho_r$ is therefore in the layer $a_r$ and is expanded there, up to the first $\rho_r$
that lies in the perimeter; for this state line~6 records $a_r + d(\rho_r,\id) = c$.
On the other hand, every value recorded in line~6 is the cost of a circuit of $\pi$, namely of a path to a state
of the perimeter followed by an optimal circuit of that state, so no recorded value is below $c$, and the
algorithm returns $c$.
If $c > B$, every recorded value exceeds $B$ for the same reason, and line~17 returns \textup{\textsc{none}}.
\end{proof}

\paragraph{Early termination.}
A state outside the perimeter of radius $R$ has distance at least $R + 1$ from the identity, and $h$ includes this
bound, so such a state passes the test of line~10 only if $g' \le B - R - 1$.
The layers $g \ge B - R$ therefore contain states of the perimeter only, which are not expanded.
The implementation tests a child against the perimeter when it is generated and stops after the layer $B - R - 1$;
it records the same values as Algorithm~\ref{alg:search}.
When a circuit of cost $c \le B$ is recorded, the bound is lowered to $c - 1$ and the search continues: the layers
built so far contain every state that the search with the smaller bound would have built.

The search is run with the bounds $B = h(\pi), h(\pi)+1, \ldots$
A bound at which the search ends without a circuit is exhausted, and the first bound at which a circuit is found is
$\QC(\pi)$.
The argument uses three facts only: $h$ never overestimates, the perimeter is exact, and no state is lost in
duplicate detection.
The worker threads share only the layer under construction, which is a set of states and does not depend on the
order in which the threads produce it. Parallel execution therefore does not affect the argument.

\subsection{Disk Variant}
\label{sec:disk}

The number of states that the layers hold together is limited by the memory left next to the tables.
In the disk variant the layers are kept on disk instead, in the manner of external-memory
search~\cite{edelkamp2004,korf2008disk}, and the memory holds only the tables and buffers of fixed size, independently of the number of states.

\paragraph{Runs.}
A state is its 64-bit key (Section~\ref{sec:graph}).
The keys are split into 64 partitions, and a child that passes the test of line~10 is appended to a buffer
selected by its weight $g'$ and its partition.
A full buffer of $2^{21}$ keys is sorted, cleared of duplicates and written as a \emph{run}: a file of ascending
keys in blocks of 4096, where each block stores its first key and then the differences between consecutive keys
in a variable-length code.
At this point a state can still occur in several runs and under several weights.

\paragraph{Building a layer.}
Line~3 of Algorithm~\ref{alg:search} is carried out when the layer $g$ is reached.
For each partition, the runs with the weight $g$ are merged into one ascending stream, the stream is compared with
the merged layers $g' < g$ of the same partition, and the keys that occur in none of them are written as the layer
$g$.
Duplicate detection is thus delayed until a layer is needed but remains complete: the layer $g$ on disk is the
same set of states as in the in-memory variant.
The partitions are independent and are merged in parallel, and when a partition has collected 16 runs of one
weight they are merged into one in the background.
Every file is written once and read from beginning to end, so the search performs no random access to the disk.

\paragraph{Circuit.}
No predecessor is stored with a state.
When the search has found the optimum, the circuit is recovered backwards from the state at which the perimeter
was met: for a state of the layer $g$, some gate $\gamma$ leads to a state of the layer $g - \QC(\gamma)$, since
the gates are involutions, and this state is located through an index of the blocks of that layer.
The rest of the circuit, from the perimeter to the identity, is read from the perimeter in the same way.

The two variants differ only in where the layers are stored.
They were compared on the functions on which both were run and return the same optimum.

\section{The Perimeter and the Heuristic}
\label{sec:heuristics}

The search of Section~\ref{sec:search} relies on a table of exact costs around the identity and on a heuristic $h$
composed of lower bounds of three kinds, with an additional bound for odd states.
Their admissibility is proved in Appendix~\ref{app:proofs}.

\subsection{The Perimeter}
\label{sec:perimeter}

The first table holds exact costs.
Dijkstra's algorithm~\cite{dijkstra1959} started at the identity and run until every function of cost at most
$R$ is settled gives $\QC$ of each of these functions.
By the symmetries of Section~\ref{sec:symmetry} one representative of each symmetry class is stored, and a state is
looked up through the representative of its class.
In the terminology of perimeter search~\cite{dillenburg1994,manzini1995} the functions of cost at most $R$ form
the \emph{perimeter} of radius $R$.
For a state found in the table the exact cost is known, and a state that is not found costs at least $R + 1$; we write
$h_{\mathrm{BFS}}$ for this bound, the stored cost inside the perimeter and $R + 1$ outside it.
Two perimeters were built (Table~\ref{tab:tables}).
The number of classes roughly doubles with every unit of cost, so the radius is limited by the memory.

\begin{table}[ht]
\centering
\caption{The two perimeters: the number of symmetry classes of functions at distance at most~$R$.}
\label{tab:tables}
\small
\begin{tabular}{rrrrr}
\toprule
$R$ & \textbf{classes} & \textbf{size} & \textbf{build time} & \textbf{peak memory} \\
\midrule
19 & $4.5\cdot 10^{7}$ & 0.8~GB  & 65\,s  & 1.7~GB \\
24 & $1.6\cdot 10^{9}$ & 25.8~GB & 36\,m  & 50~GB \\
\bottomrule
\end{tabular}
\end{table}

\subsection{Pattern Databases}
\label{sec:columns}

A pattern database~\cite{culberson1998pdb} stores the exact distances in a projection of the state space; a path
in $G$ projects to a path of at most the same weight, so the stored distance is a lower bound.
The heuristic uses projections of two kinds.
\begin{itemize}[nosep]
  \item \emph{Columns.} A gate transforms each column on its own (Section~\ref{sec:graph}), so one column or a
        pair of columns can be followed separately.
        The \emph{one-column bound} is the distance of $\sigma_j$ to $\id_j$ among the $2^{16}$ Boolean functions,
        maximized over the four columns.
        In the \emph{additive one-column bound} every gate is charged to the column of its target line only, and
        the four distances are summed; the charges split the cost of a circuit among the columns, which is the
        condition for adding pattern databases~\cite{korf2002disjoint}.
        The \emph{two-column bound} is the distance of $(\sigma_i,\sigma_j)$ to
        $(\id_i,\id_j)$, maximized over the six pairs $i < j$; each of the six tables covers the $6.3\cdot 10^{7}$ pairs of columns that occur in reversible functions.
  \item \emph{Rows.}\label{sec:rows} The projection keeps the rows in which 8 of the 16 output values occur and
        forgets the other eight values.
        There are two tables, for the values $\{0,\ldots,7\}$ and $\{8,\ldots,15\}$, with
        $16!/8! \approx 5.2\cdot 10^{8}$ projected states each, and the bound is the larger of the two distances.
\end{itemize}
We write $h_{\mathrm{tab}}$ for the maximum of $h_{\mathrm{BFS}}$, the three column bounds and the row bound.

\subsection{Parity--Transposition Bound}
\label{sec:rowswap}

An optimal circuit of an odd function $\sigma$ contains a $T_4$ gate (Section~\ref{sec:parity}).
This gate alone costs $\QC(T_4) = 13$. Without it, the circuit computes a function whose truth table is that of
$\sigma$ with two entries exchanged, which gives the following bound~\cite{podlaski2026layered}.

\begin{lemma}[Parity--transposition bound~\cite{podlaski2026layered}]
\label{lem:rowswap}
Let $\sigma$ be odd, and for two rows $i < j$ let $\sigma^{ij}$ be the function whose truth table is that of
$\sigma$ with the entries of the rows $i$ and $j$ exchanged. Then
\[
  d(\sigma,\id) \;\ge\; \QC(T_4) + \min_{i<j}\, d(\sigma^{ij},\id), \qquad \QC(T_4) = 13 .
\]
\end{lemma}

The search evaluates an odd state with the larger of $h_{\mathrm{tab}}(\sigma)$ and
$13 + \min_{i<j} h_{\mathrm{tab}}(\sigma^{ij})$, and an even state with $h_{\mathrm{tab}}$.
There are 120 pairs of rows, but the loop over them ends as soon as one pair keeps the state within the bound of
the search.
The resulting heuristic $h$ is admissible. It need not be consistent, but the search of
Section~\ref{sec:search} does not require consistency.

\section{Verification of the Results}
\label{sec:validation}

Proposition~\ref{prop:sound} has two hypotheses about the tables: the perimeter contains exactly the functions
of cost at most $R$, each with its exact cost, and the heuristic is admissible.
This section describes the verification of both hypotheses for the tables used in the computations, the tests of
the search, and the verification of the circuits.

\paragraph{Certificate of the perimeter.}
A certificate checks, for every stored entry of distance $c > 0$ and every gate of cost $w$ applied on either
side, that some neighbour is stored with the distance $c - w$ and none with a smaller one, that every neighbour
with $c + w \le R$ is stored with a distance of at most $c + w$, and that the identity is the only entry of
distance~0.
By induction on $c$ these conditions imply that the stored distance is the exact one and that every function at
distance at most $R$ is in the table.
The certificate passed on all $1.6\cdot 10^{9}$ entries of the perimeter of radius 24, in 63 minutes.
In addition, the perimeter of radius 24 agrees with a brute-force enumeration without symmetry reduction on all
$7.5\cdot 10^{6}$ functions of cost at most 11.

\paragraph{Comparison of the bounds with exact costs.}
The same pass evaluates the one-column, additive one-column and two-column bounds, the row pattern databases and
the parity bound on every entry of the perimeter and compares them with the stored cost.
None of them exceeds it on any entry.
The parity--transposition bound of Lemma~\ref{lem:rowswap} was evaluated on $3.8\cdot 10^{6}$ odd functions sampled
from the perimeter of radius 24: it never exceeds the exact cost and equals it on 75\% of them.

\paragraph{Certificate of the heuristic tables.}
The pass above compares the bounds with the exact distance inside the perimeter only.
The tables themselves are checked on their whole domain.
Each of them is a function $H$ of a projection of the state (one column, two columns, or the rows that hold eight
output values), and a gate $g$ maps a projection to a projection, $x \mapsto g_A(x)$ in the notation of
Lemma~\ref{lem:abs}.
The certificate enumerates the $12{,}870$ balanced columns, the $6.3\cdot 10^{7}$ pairs of columns for each of the
six pairs and the $5.2\cdot 10^{8}$ placements of eight values for each of the two databases, and checks that $H$
is 0 at the identity and that $H(x) \le w_H(g) + H(g_A(x))$ for every projected state $x$ and each of the 32 gates
$g$, where $w_H(g) = \QC(g)$, except in the additive one-column tables, where $w_H(g)$ is $\QC(g)$ in the table of
the target line of $g$ and 0 in the other three.
Summed along a circuit that takes $\sigma$ to the identity, the inequalities bound $H(\varphi(\sigma))$ by the sum
of the charges, which is at most the cost of the circuit.
Every table is therefore a lower bound on every function, independently of the program that built it.
The certificate passed with no violation in 2 minutes.

\paragraph{Search.}
The search was tested on 40 functions of cost 13 taken from the perimeter, with the perimeter of the search cut to
radius 10 so that the layers have to be built: it finds a circuit with the bound set to the cost and exhausts the
bound set one below it.
The proofs of four functions were carried out with perimeters of radius 14, 19 and 24, with the same costs
(Table~\ref{tab:ablation}).

\paragraph{Circuits.}
The 38 circuits of Appendix~\ref{app:circuits} were simulated on all 16 inputs by a separate program, which
also adds up the costs of the gates. Each circuit computes its function at the stated cost.

\section{Results}
\label{sec:results}

\subsection{The 38 Functions}
\label{sec:benchmarks}

The benchmark set consists of 38 4-bit reversible functions with a published NCT circuit that realizes the
function and could be replayed. They come from three sources:
\begin{itemize}[nosep]
  \item thirteen from the benchmarks page~\cite{maslovbench} and from Szyprowski and
        Kerntopf~\cite{szyprowski2011qc}: \texttt{hwb4}, \texttt{4\_49} and
        \texttt{nth\_prime4\_inc}~\cite{miller2003dac}, \texttt{decode42}~\cite{gupta2006synthesis} (in RevLib
        also as \texttt{aj-e11}), \texttt{rd32}~\cite{feynman1986}, the representatives
        \texttt{4b15g\_1}--\texttt{4b15g\_5} of the five classes of functions that need 15 gates, the maximum, in
        a gate-count optimal circuit~\cite{golubitsky2010}, and \texttt{oc6}--\texttt{oc8}
        of~\cite{saeedi2007substitution};
  \item three from RevLib~\cite{wille2008revlib}: \texttt{mini\_alu}, \texttt{mod10\_171} and
        \texttt{mod10\_176};
  \item 22 from Wang et~al.~\cite{wang2015vlea}, who optimize exactly this cost: twelve
        of the random functions \texttt{APP2.1}--\texttt{APP2.13} of~\cite{younes2011} and ten of the functions
        \texttt{g1}--\texttt{g12} of~\cite{yang2008bidi}.
\end{itemize}

The same name can denote different permutations in different sources, depending on which line is taken as the
most significant bit and on the direction in which a circuit is read, and the cost changes with the permutation.
Appendix~\ref{app:tt} therefore prints the truth table of every function in the conventions of
Section~\ref{sec:costmodel}.
The truth tables were checked against published circuits wherever we compare with one: all 29 NCT circuits printed
for eleven of the functions on the benchmarks page~\cite{maslovbench} and in Tables~III--V
of~\cite{szyprowski2011qc}, and 22 circuits of~\cite{wang2015vlea}, realize our truth tables.

\subsection{Certified Optima and Comparison with the Literature}

Table~\ref{tab:f56} gives the certified optimum of every function.
The column \textbf{best} is the cost of the best published NCT circuit that we could verify, priced gate by gate
as in Section~\ref{sec:costmodel}: for the first group the minimum over the 29 circuits above, the three NCT circuits
of \texttt{nth\_prime4\_inc} of~\cite{szyprowski2011qc} and the circuit of \texttt{rd32} on the page.
All of these circuits were replayed and realize the truth tables of Appendix~\ref{app:tt}.

\begin{table}[ht]
\centering
\caption{Certified optima of the 38 functions (\textbf{QC}). \textbf{best}: cost of the best verified published
NCT circuit, from \textsuperscript{a}\,\cite{maslovbench,szyprowski2011qc},
\textsuperscript{b}\,\cite{wang2015vlea} or \textsuperscript{c}\,RevLib~\cite{wille2008revlib}; bold: improvement. $g$, $T_3$, $T_4$: number of gates, of $T_3$ gates and of $T_4$ gates in the
optimal circuit of Appendix~\ref{app:circuits}. \textbf{states}: states expanded in the proof (all bounds,
perimeter of radius 24); 0 means that the function itself is in the perimeter.}
\label{tab:f56}
\scriptsize\setlength{\tabcolsep}{2.5pt}
\begin{tabular}{lrrrrrr@{\hspace{2.6em}}lrrrrrr}
\toprule
\textbf{function} & \textbf{best} & \textbf{QC} & $g$ & $T_3$ & $T_4$ & \textbf{states} &
\textbf{function} & \textbf{best} & \textbf{QC} & $g$ & $T_3$ & $T_4$ & \textbf{states} \\
\midrule
\texttt{hwb4} & 23\textsuperscript{a} & 23 & 11 & 3 & 0 & 0 & \texttt{APP2.4} & 34\textsuperscript{b} & 34 & 10 & 3 & 1 & 888 \\
\texttt{4\_49} & 32\textsuperscript{a} & \imp{31} & 15 & 4 & 0 & 69{,}568 & \texttt{APP2.5} & 29\textsuperscript{b} & 29 & 9 & 5 & 0 & 2{,}797 \\
\texttt{mini\_alu} & 62\textsuperscript{c} & \imp{24} & 8 & 4 & 0 & 0 & \texttt{APP2.7} & 29\textsuperscript{b} & \imp{25} & 9 & 4 & 0 & 1 \\
\texttt{nth\_prime4\_inc} & 34\textsuperscript{a} & 34 & 14 & 5 & 0 & 1{,}003{,}006 & \texttt{APP2.8} & 43\textsuperscript{b} & \imp{39} & 11 & 4 & 1 & 98 \\
\texttt{mod10\_176} & 43\textsuperscript{c} & \imp{25} & 9 & 4 & 0 & 1 & \texttt{APP2.9} & 33\textsuperscript{b} & \imp{32} & 12 & 2 & 1 & 187 \\
\texttt{decode42} & 30\textsuperscript{a} & 30 & 10 & 2 & 1 & 43 & \texttt{APP2.10} & 38\textsuperscript{b} & \imp{36} & 12 & 3 & 1 & 178 \\
\texttt{mod10\_171} & 58\textsuperscript{c} & \imp{39} & 11 & 4 & 1 & 123 & \texttt{APP2.11} & 31\textsuperscript{b} & \imp{30} & 10 & 5 & 0 & 11{,}549 \\
\texttt{4b15g\_1} & 43\textsuperscript{a} & 43 & 15 & 4 & 1 & 286{,}315 & \texttt{APP2.12} & 32\textsuperscript{b} & 32 & 8 & 3 & 1 & 7 \\
\texttt{4b15g\_2} & 35\textsuperscript{a} & 35 & 15 & 5 & 0 & 1{,}426{,}390 & \texttt{APP2.13} & 45\textsuperscript{b} & \imp{41} & 13 & 4 & 1 & 15{,}059 \\
\texttt{4b15g\_3} & 35\textsuperscript{a} & 35 & 15 & 5 & 0 & 2{,}018{,}170 & \texttt{g1} & 12\textsuperscript{b} & 12 & 4 & 2 & 0 & 0 \\
\texttt{4b15g\_4} & 39\textsuperscript{a} & 39 & 15 & 3 & 1 & 321 & \texttt{g2} & 14\textsuperscript{b} & 14 & 6 & 2 & 0 & 0 \\
\texttt{4b15g\_5} & 39\textsuperscript{a} & \imp{35} & 15 & 5 & 0 & 1{,}648{,}980 & \texttt{g3} & 15\textsuperscript{b} & 15 & 7 & 2 & 0 & 0 \\
\texttt{oc6} & 40\textsuperscript{a} & 40 & 12 & 4 & 1 & 600 & \texttt{g4} & 21\textsuperscript{b} & 21 & 9 & 3 & 0 & 0 \\
\texttt{oc7} & 41\textsuperscript{a} & 41 & 13 & 4 & 1 & 5{,}699 & \texttt{g6} & 25\textsuperscript{b} & 25 & 9 & 4 & 0 & 1 \\
\texttt{oc8} & 40\textsuperscript{a} & 40 & 12 & 4 & 1 & 661 & \texttt{g7} & 23\textsuperscript{b} & 23 & 7 & 4 & 0 & 0 \\
\texttt{rd32} & 12\textsuperscript{a} & \imp{9} & 5 & 1 & 0 & 0 & \texttt{g8} & 27\textsuperscript{b} & 27 & 11 & 4 & 0 & 35 \\
\texttt{APP2.1} & 31\textsuperscript{b} & \imp{30} & 10 & 2 & 1 & 18 & \texttt{g10} & 28\textsuperscript{b} & \imp{27} & 11 & 4 & 0 & 145 \\
\texttt{APP2.2} & 40\textsuperscript{b} & 40 & 12 & 4 & 1 & 791 & \texttt{g11} & 27\textsuperscript{b} & 27 & 11 & 4 & 0 & 149 \\
\texttt{APP2.3} & 32\textsuperscript{b} & \imp{28} & 12 & 4 & 0 & 320 & \texttt{g12} & 35\textsuperscript{b} & \imp{32} & 12 & 5 & 0 & 178{,}966 \\
\bottomrule
\end{tabular}
\end{table}

\paragraph{Published circuits.}
Of the 38 published circuits, 22 already have the optimal cost. For these functions our contribution is the proof
that no cheaper circuit exists.
The other 16 are improved.
Among the circuits that had been optimized for quantum cost the improvements are small: \texttt{4\_49} by 1 and
\texttt{4b15g\_5} by 4 among the classical benchmarks, and ten of the 22 circuits of~\cite{wang2015vlea} by 1 to 4.
The other four improvements are large because the published circuits were not optimized for this cost: the RevLib
circuits of \texttt{mini\_alu}, \texttt{mod10\_171} and \texttt{mod10\_176} (62, 58 and 43 against 24, 39 and 25)
contain several $T_4$ gates, and the circuit of \texttt{rd32} (12 against 9) was designed for the adder with a
constant input and not for the permutation.
The circuits of the benchmarks page were selected for their cost with the pair pricing of
Section~\ref{sec:costmodel}, so under gate-by-gate pricing such a circuit can be up to four units above the optimum.
The circuits printed in~\cite{wang2015vlea} for \texttt{APP2.6}, \texttt{g5} and \texttt{g9} realize other
functions and are left out.
No published circuit is cheaper than a certified optimum.

\paragraph{Structure of the optimal circuits.}
The 15 odd functions have exactly one $T_4$ gate in the optimal circuit found, the 23 even functions none.
The largest optimum is 43 (\texttt{4b15g\_1}), and no optimal circuit found has more than 15 gates.

\subsection{Contribution of the Lower Bounds}
\label{sec:ablation}

To measure the parts of the heuristic separately we ran an ablation (Table~\ref{tab:ablation}).
For two even and two odd functions we repeated the proof with one part switched off at a time, and with
the perimeter of radius 14 and of radius 24 in place of 19.
Every run certifies the same optimum.

\begin{table}[ht]
\centering
\caption{States expanded in the proofs (all bounds from $h(\pi)$ to the optimum) and running time, with
the full heuristic and the perimeter of radius 19, with one part switched off, and with another radius. Disk
variant of the search, limit 45 minutes per run.}
\label{tab:ablation}
\footnotesize\setlength{\tabcolsep}{4pt}
\begin{tabular}{l@{\quad}rr@{\quad}rr@{\quad}rr@{\quad}rr}
\toprule
 & \multicolumn{2}{c}{\texttt{4\_49} (even)} & \multicolumn{2}{c}{\texttt{4b15g\_5} (even)}
 & \multicolumn{2}{c}{\texttt{oc7} (odd)} & \multicolumn{2}{c}{\texttt{4b15g\_1} (odd)} \\
\textbf{variant} & \textbf{states} & \textbf{time} & \textbf{states} & \textbf{time} & \textbf{states} & \textbf{time} & \textbf{states} & \textbf{time} \\
\midrule
full heuristic, $R = 19$       & 242{,}447     & 4\,s  & 5{,}596{,}050  & 19\,s  & 358{,}466       & 30\,s   & 3{,}611{,}794  & 123\,s \\
no two-column bound            & 1{,}404{,}989 & 7\,s  & 46{,}707{,}353 & 100\,s & 6{,}114{,}949   & 88\,s   & 34{,}149{,}847 & 408\,s \\
no row pattern databases       & 270{,}167     & 4\,s  & 6{,}968{,}111  & 22\,s  & 708{,}046       & 44\,s   & 5{,}341{,}101  & 153\,s \\
no parity--transposition bound & 242{,}447     & 4\,s  & 5{,}596{,}050  & 19\,s  & 584{,}207{,}258 & 1482\,s & \multicolumn{2}{c}{$>$\,45\,min} \\
perimeter $R = 14$             & 248{,}566     & 5\,s  & 5{,}597{,}707  & 17\,s  & 367{,}350       & 22\,s   & 3{,}715{,}583  & 82\,s \\
perimeter $R = 24$             & 69{,}568      & 9\,s & 1{,}648{,}980  & 17\,s  & 5{,}699         & 10\,s    & 286{,}315      & 16\,s \\
\bottomrule
\end{tabular}
\end{table}

For the odd functions the parity--transposition bound of Section~\ref{sec:rowswap} has the largest effect.
Without it the proof of \texttt{oc7} expands 1630 times more states, and the proof of \texttt{4b15g\_1} does not
finish within the limit of 45 minutes, against 2 minutes with the bound.
For the even functions it changes nothing, since it applies to odd states only.
The two-column bound reduces the number of states by a factor of 6 to 17 on all four functions, and the row
pattern databases by a factor of 1.1 to 2.
Switching off the one-column bound, the additive one-column bound or the bound 13 for odd states alone does not
change the number of states on any of the four functions, i.e., these parts are dominated by the two-column bound
and by the parity--transposition bound.
A perimeter of radius 14 gives almost the same numbers as radius 19, whereas radius 24 reduces the number of
states by a factor of 3 to 63.

\subsection{Running Time and Memory}

The search is implemented in the Go programming language. All runs used an AMD Ryzen~9 9900X3D processor (12 cores, 24 threads) with 60~GB of
memory and NVMe storage.
With the perimeter of radius 24 and the disk variant, the largest proof expands $2.0\cdot 10^{6}$ states
(\texttt{4b15g\_3}, Table~\ref{tab:f56}); a state is counted once for every bound in which it is expanded.
The 38 proofs together expand $6.7\cdot 10^{6}$ states and take 337\,s on an idle machine, between 6 and 12\,s
per function. Almost all of this time is the loading of the tables, which every run repeats; the peak memory is
38~GB.

The perimeter of radius 24 needs 50~GB of memory to build.
Table~\ref{tab:resources} shows that the method does not depend on it: with the perimeter of radius 19, which is built
in about a minute with less than 2~GB, each of eleven benchmark functions is proved optimal in less than two minutes.
The in-memory variant is slower on the small proofs, because it first allocates its table of states; the disk variant
needs at most 26~GB of memory.

\begin{table}[ht]
\centering
\caption{Proof effort on eleven functions, perimeter of radius 19. \textbf{states}: states expanded, summed over
all bounds from $h(\pi)$ to the optimum; \textbf{time}: wall-clock time including the loading of the tables;
\textbf{memory}: peak resident memory of the process. The first six functions were run with the in-memory variant, the last five with
the disk variant.}
\label{tab:resources}
\small\setlength{\tabcolsep}{6pt}
\begin{tabular}{lrrr}
\toprule
\textbf{function} & \textbf{states} & \textbf{time} & \textbf{memory} \\
\midrule
\texttt{hwb4}     & 220           & 9\,s        & 30~GB \\
\texttt{decode42} & 77            & 6\,s         & 19~GB \\
\texttt{4\_49}    & 242{,}344     & 24\,s        & 34~GB \\
\texttt{4b15g\_2} & 2{,}573{,}794 & 43\,s  & 34~GB \\
\texttt{4b15g\_3} & 2{,}833{,}878 & 45\,s  & 34~GB \\
\texttt{4b15g\_5} & 5{,}596{,}050 & 51\,s  & 34~GB \\
\texttt{4b15g\_4} & 19{,}555      & 5\,s         & 14~GB \\
\texttt{oc6}      & 181{,}819     & 18\,s        & 23~GB \\
\texttt{oc8}      & 114{,}107     & 13\,s        & 20~GB \\
\texttt{oc7}      & 358{,}466     & 25\,s        & 25~GB \\
\texttt{4b15g\_1} & 3{,}611{,}794 & 101\,s  & 26~GB \\
\bottomrule
\end{tabular}
\end{table}

In the last bound the number of states expanded before the circuit is found depends on the variant of the search,
so some counts in Tables~\ref{tab:ablation} and~\ref{tab:resources} differ slightly.

Most of the memory goes to the tables, which are loaded once per run.
The two-column tables take 9.7~GB, the two row pattern databases 1.0~GB, and the perimeter 0.8 or 25.8~GB
(Table~\ref{tab:tables}). A state of the search takes 9 bytes.
The tables are computed once and reused for all functions: the six two-column tables in 3 minutes and each row
pattern database in about 2 minutes, in addition to the perimeter.

\section{Conclusion}
\label{sec:conclusion}

We presented a method that finds an NCT circuit of minimum quantum cost for any 4-bit reversible function and proves
that it is optimal, and applied it to 38 benchmark functions.
Of the 38 published NCT circuits we could compare with, 22 are optimal; of the other 16, twelve had been
optimized for the quantum cost and are improved by 1 to 4.
Each proof is an exhausted layered search, whose correctness has a short argument, over a perimeter and pattern
databases that are certified entry by entry; all 38 proofs together take less than six minutes.

The optima are reference values for heuristic synthesis methods on four lines.
The method handles any 4-bit reversible function in the same way, but it does not scale to five lines: the
perimeter and the pattern databases enumerate parts of $S_{16}$, and for $32!$ functions the same constructions
cover a negligible part of the space.

\paragraph{Data availability.}
Appendices~\ref{app:tt} and~\ref{app:circuits} contain everything needed to check the upper bounds.
The truth tables and the optimal circuits in machine-readable form, the programs, the scripts that build the
tables, and the logs of all runs are archived at Zenodo, \href{https://doi.org/10.5281/zenodo.25669686}{doi:10.5281/zenodo.25669686}.

{\footnotesize
\bibliographystyle{unsrt}
\bibliography{references}
}

\appendix

\section{Admissibility of the Lower Bounds}
\label{app:proofs}

\begin{lemma}[Abstraction]
\label{lem:abs}
Let $\varphi$ map the reversible functions to a set $A$, and let every $g \in \mathcal{L}$ have a map
$g_A\colon A \to A$ with $\varphi(\sigma\pi_g) = g_A(\varphi(\sigma))$ for all $\sigma$, and a weight
$0 \le w_A(g) \le \QC(g)$.
Let $D(a)$ be the shortest-path distance from $a$ to $\varphi(\id)$ in the graph on $A$ with the edges
$a \to g_A(a)$ of weight $w_A(g)$. Then $D(\varphi(\sigma)) \le d(\sigma,\id)$.
\end{lemma}
\begin{proof}
The image under $\varphi$ of a shortest path from $\sigma$ to $\id$ in $G$ is a path from $\varphi(\sigma)$ to
$\varphi(\id)$ whose edges weigh no more than the original ones.
\end{proof}

\paragraph{Column bounds.}
Take $\varphi(\sigma) = \sigma_j$ or $\varphi(\sigma) = (\sigma_i,\sigma_j)$, with $g_A$ the reordering of the rows
by $\pi_g$ and $w_A = \QC$. The condition of Lemma~\ref{lem:abs} holds because
$(\sigma\pi_g)_j(x) = \sigma_j(\pi_g(x))$. Hence the one-column and the two-column bounds are admissible, and so
are their maxima over the columns and over the pairs.

\paragraph{Row pattern databases.}
For a set $W$ of output values take $\varphi(\sigma) = \sigma^{-1}|_W$, the rows in which the values of $W$ occur.
Since $(\sigma\pi_g)^{-1} = \pi_g\sigma^{-1}$, the gate acts by $g_A(a) = \pi_g \circ a$, and Lemma~\ref{lem:abs}
applies with $w_A = \QC$.

\begin{lemma}[Additive one-column bound]
For a line $j$ let $w_j(g) = \QC(g)$ if $j$ is the target line of $g$ and $w_j(g) = 0$ otherwise, and let $D_j$ be
the distance of Lemma~\ref{lem:abs} for $\varphi(\sigma) = \sigma_j$ with the weights $w_j$.
Then $\sum_{j=1}^{4} D_j(\sigma_j) \le d(\sigma,\id)$.
\end{lemma}
\begin{proof}
Let $g_1,\ldots,g_m$ label a shortest path from $\sigma$ to $\id$. By the proof of Lemma~\ref{lem:abs},
$D_j(\sigma_j) \le \sum_i w_j(g_i)$. Every gate has exactly one target line, so
$\sum_j \sum_i w_j(g_i) = \sum_i \QC(g_i) = d(\sigma,\id)$.
\end{proof}

\begin{lemma}[Symmetry]
Let $\rho$ be the permutation of the rows induced by a relabeling of the four lines.
Then $\QC(\rho\sigma\rho^{-1}) = \QC(\sigma)$ and $\QC(\sigma^{-1}) = \QC(\sigma)$ for every reversible
function~$\sigma$.
\end{lemma}
\begin{proof}
For a gate $g$, $\rho\pi_g\rho^{-1} = \pi_{g'}$, where $g'$ is $g$ with its lines relabeled, a library gate of
the same type and cost. Conjugating a circuit of $\sigma$ gate by gate gives a circuit of $\rho\sigma\rho^{-1}$
of the same cost, and the relabeling can be undone. Reversing a circuit of $\sigma$ gives a circuit of
$\sigma^{-1}$, because the gates are involutions.
\end{proof}

Consequently the distance to the identity is constant on symmetry classes, and the perimeter may store one
representative per class: a state is looked up through the representative of its class.
The parity bound holds because every circuit of an odd function contains a $T_4$ gate
(Section~\ref{sec:parity}), the bound $R + 1$ outside the perimeter because the perimeter is complete
(Section~\ref{sec:validation}), and the parity--transposition bound by Lemma~\ref{lem:rowswap}.

\section{Truth Tables of the 38 Functions}
\label{app:tt}

The $x$-th hexadecimal digit is $\pi(x)$, $x = 0,\ldots,15$, in the conventions of Section~\ref{sec:costmodel}.

\medskip\noindent
{\scriptsize\setlength{\tabcolsep}{4pt}
\begin{tabular}{@{}llllll@{}}
\toprule
\texttt{hwb4} & \texttt{024c859b16ad3e7f} & \texttt{oc7} & \texttt{6f95dc372a1b0e48} & \texttt{APP2.12} & \texttt{6f019274ba5c3ed8} \\
\texttt{4\_49} & \texttt{f1c356870ad924eb} & \texttt{oc8} & \texttt{b3927dfe814a0c65} & \texttt{APP2.13} & \texttt{93abcd1708e2f456} \\
\texttt{mini\_alu} & \texttt{012345eb86a9cfd7} & \texttt{rd32} & \texttt{07694bad8fe1c325} & \texttt{g1} & \texttt{0123456789dcefba} \\
\texttt{nth\_prime4\_inc} & \texttt{02357bd14689acef} & \texttt{APP2.1} & \texttt{c7250feb63a1894d} & \texttt{g2} & \texttt{012345678acefdb9} \\
\texttt{mod10\_176} & \texttt{1234567890bcdefa} & \texttt{APP2.2} & \texttt{7e96b0d25fac1438} & \texttt{g3} & \texttt{01234567b9fda8ec} \\
\texttt{decode42} & \texttt{1248035679abcdef} & \texttt{APP2.3} & \texttt{af07e961dc53b842} & \texttt{g4} & \texttt{0123d5f764b9eca8} \\
\texttt{mod10\_171} & \texttt{1234567890abcdef} & \texttt{APP2.4} & \texttt{c9be678a2345fd01} & \texttt{g6} & \texttt{0123d5f764b9a8ec} \\
\texttt{4b15g\_1} & \texttt{15089b2f3c46aed7} & \texttt{APP2.5} & \texttt{01f8459ebc763da2} & \texttt{g7} & \texttt{01234d6feca8b975} \\
\texttt{4b15g\_2} & \texttt{1904a82b3f5c7ed6} & \texttt{APP2.7} & \texttt{6b54201fe3c879da} & \texttt{g8} & \texttt{0123e5d7649a8bcf} \\
\texttt{4b15g\_3} & \texttt{317db08f25a69ec4} & \texttt{APP2.8} & \texttt{cf58321a7ed6b094} & \texttt{g10} & \texttt{01abc57fe438296d} \\
\texttt{4b15g\_4} & \texttt{31b7809526fde4ac} & \texttt{APP2.9} & \texttt{016578f2edc3b49a} & \texttt{g11} & \texttt{0123c98fbe54da67} \\
\texttt{4b15g\_5} & \texttt{35b1809726eda4cf} & \texttt{APP2.10} & \texttt{0a2f894165e3cdb7} & \texttt{g12} & \texttt{013a6b2f8e4d795c} \\
\texttt{oc6} & \texttt{902fb678e34d51ca} & \texttt{APP2.11} & \texttt{89a247650fd3ce1b} &  &  \\
\bottomrule
\end{tabular}}

\section{Certified Optimal Circuits}
\label{app:circuits}

Gates are applied from left to right, and line~1 carries the most significant bit.
$N(t) = \NOT(t)$, $C(c;t) = \CNOT(c;t)$, $T(ab;t) = T_3(a,b;t)$ and $T(abc;t) = T_4(a,b,c;t)$.

{\scriptsize\setlength{\tabcolsep}{4pt}
\begin{longtable}{@{}lrp{0.80\textwidth}@{}}
\toprule
\textbf{function} & \textbf{QC} & \textbf{circuit} \\
\midrule
\endhead
\texttt{hwb4} & 23 & C(1;3) T(24;1) C(2;1) C(3;2) C(4;2) T(12;4) T(34;1) C(2;3) C(4;2) C(3;4) C(1;3) \\
\texttt{4\_49} & 31 & C(4;3) C(4;2) T(12;4) T(34;1) C(2;3) C(4;2) C(2;1) T(12;3) C(3;4) N(1) C(1;4) T(34;1) C(1;3) C(2;4) C(1;2) \\
\texttt{mini\_alu} & 24 & T(23;4) C(2;3) T(14;2) C(1;4) C(2;3) T(23;1) C(1;4) T(14;2) \\
\texttt{nth\_prime4\_inc} & 34 & C(1;3) C(3;2) T(23;1) T(14;3) C(4;3) C(2;3) C(1;4) C(3;2) C(3;4) T(24;3) C(1;4) T(13;4) T(24;1) C(3;2) \\
\texttt{mod10\_176} & 25 & C(1;2) T(34;1) T(12;3) C(1;2) T(34;1) C(1;3) C(4;3) N(4) T(12;3) \\
\texttt{decode42} & 30 & C(2;3) C(1;4) C(4;2) T(12;3) T(234;1) C(3;4) T(13;4) C(4;2) C(4;3) N(4) \\
\texttt{mod10\_171} & 39 & N(2) T(12;3) C(4;2) T(12;4) C(1;2) T(234;1) T(34;2) C(4;3) N(4) T(12;4) C(4;2) \\
\texttt{4b15g\_1} & 43 & C(3;1) T(24;3) C(1;4) T(34;1) T(123;4) C(2;4) C(1;2) C(4;3) T(24;1) C(3;2) C(3;4) C(1;3) N(4) T(13;4) C(2;3) \\
\texttt{4b15g\_2} & 35 & T(13;4) C(3;2) C(2;1) C(1;4) T(14;3) T(23;1) C(1;2) C(3;2) C(4;1) C(3;4) T(12;4) T(34;2) C(1;4) C(2;3) N(4) \\
\texttt{4b15g\_3} & 35 & N(1) C(3;2) C(1;3) T(34;1) C(2;4) T(13;2) T(12;3) T(34;1) T(12;4) C(1;2) C(4;1) C(1;3) C(3;2) C(2;1) N(3) \\
\texttt{4b15g\_4} & 39 & C(1;3) C(2;1) T(13;2) C(2;4) T(234;1) C(1;2) C(4;1) N(1) C(1;3) C(2;1) C(1;4) T(14;2) T(23;1) C(1;3) C(3;2) \\
\texttt{4b15g\_5} & 35 & T(23;1) C(4;1) C(1;3) C(1;2) T(24;1) C(1;4) C(3;1) T(13;2) C(2;3) C(4;2) T(23;1) C(1;2) N(3) T(14;3) C(3;4) \\
\texttt{oc6} & 40 & C(2;4) C(1;2) T(23;1) T(14;3) T(134;2) T(23;4) C(2;3) C(3;1) T(14;2) N(4) C(4;1) C(3;4) \\
\texttt{oc7} & 41 & T(34;2) C(3;1) N(3) C(2;4) T(13;2) T(14;3) T(234;1) C(2;1) C(4;1) C(3;4) N(4) T(12;3) C(3;2) \\
\texttt{oc8} & 40 & T(12;3) C(4;3) N(4) T(134;2) C(3;1) T(14;3) C(2;4) C(3;4) N(3) T(14;3) T(34;1) C(2;4) \\
\texttt{rd32} & 9 & C(3;1) C(3;2) C(4;3) T(23;1) C(4;2) \\
\texttt{APP2.1} & 30 & C(4;3) T(234;1) C(3;2) C(4;1) C(1;3) T(34;2) T(12;3) C(4;2) N(2) C(2;1) \\
\texttt{APP2.2} & 40 & N(2) C(4;3) T(123;4) N(1) C(4;1) T(13;2) C(1;3) T(14;3) T(23;1) C(4;3) T(14;3) N(4) \\
\texttt{APP2.3} & 28 & T(14;2) T(24;1) C(1;4) C(2;3) C(2;4) T(34;1) C(1;3) C(2;1) N(3) C(3;1) T(23;4) C(4;2) \\
\texttt{APP2.4} & 34 & N(2) N(1) C(2;4) T(124;3) C(2;4) N(3) C(3;2) T(23;1) T(14;3) T(13;4) \\
\texttt{APP2.5} & 29 & C(3;4) T(24;3) C(3;1) C(1;3) T(13;4) T(24;1) C(3;2) T(14;2) T(12;3) \\
\texttt{APP2.7} & 25 & T(24;3) C(1;4) N(2) T(34;2) T(12;4) C(4;2) C(3;4) N(3) T(34;1) \\
\texttt{APP2.8} & 39 & N(3) N(2) C(3;1) T(123;4) T(14;2) C(4;3) T(23;1) T(24;3) T(14;2) C(3;1) N(4) \\
\texttt{APP2.9} & 32 & C(3;4) C(4;2) T(13;4) T(24;1) N(4) C(4;1) C(4;3) C(3;2) T(124;3) C(2;4) C(1;2) N(1) \\
\texttt{APP2.10} & 36 & C(4;2) T(23;1) C(4;3) C(2;1) T(123;4) C(2;3) C(1;2) C(2;4) T(34;1) C(1;3) C(2;4) T(23;1) \\
\texttt{APP2.11} & 30 & C(4;2) T(23;1) T(14;2) T(23;1) T(24;3) T(13;4) C(4;2) C(2;1) C(4;3) N(1) \\
\texttt{APP2.12} & 32 & C(2;4) T(24;1) T(124;3) C(1;2) N(3) T(12;4) C(3;2) T(24;1) \\
\texttt{APP2.13} & 41 & N(1) C(3;4) C(1;3) T(23;4) T(14;3) C(4;1) C(2;1) T(134;2) C(2;4) T(34;1) C(1;4) T(12;4) C(4;3) \\
\texttt{g1} & 12 & C(2;4) T(13;2) C(2;4) T(12;3) \\
\texttt{g2} & 14 & C(2;4) C(3;4) T(13;2) T(14;3) C(2;4) C(3;4) \\
\texttt{g3} & 15 & C(2;3) T(13;2) C(2;3) C(3;4) C(1;3) T(14;3) C(3;4) \\
\texttt{g4} & 21 & C(3;4) C(1;3) T(14;3) C(2;4) C(3;4) T(14;2) T(24;1) C(1;4) C(2;4) \\
\texttt{g6} & 25 & T(13;2) C(3;4) C(1;2) C(1;4) T(14;3) C(2;1) C(3;4) T(24;1) T(12;4) \\
\texttt{g7} & 23 & C(3;4) T(14;3) C(1;3) C(3;4) T(14;2) T(12;4) T(24;1) \\
\texttt{g8} & 27 & T(13;2) C(3;4) C(1;4) C(1;2) T(14;3) C(3;4) T(24;1) C(1;3) C(2;1) T(13;4) C(2;3) \\
\texttt{g10} & 27 & C(3;4) T(14;3) C(3;4) C(1;3) T(24;1) T(14;2) C(3;1) T(12;4) C(1;2) C(3;2) C(2;1) \\
\texttt{g11} & 27 & C(2;3) T(13;2) C(1;3) C(3;4) C(2;1) T(14;2) T(23;4) C(1;2) T(14;3) C(2;4) C(3;4) \\
\texttt{g12} & 32 & C(4;3) C(2;3) T(13;4) T(24;3) T(13;2) C(2;1) C(2;4) C(4;3) T(13;2) C(2;3) T(34;1) C(3;4) \\
\bottomrule
\end{longtable}}

\end{document}